\documentclass[aps,prd,twocolumn,superscriptaddress,nofootinbib,longbibliography]{revtex4-1}

\usepackage{amsmath,amssymb,amsthm,bm,graphicx,xcolor,mathrsfs}
\usepackage[caption=false]{subfig}
\usepackage[colorlinks=true,linkcolor=blue,citecolor=blue,urlcolor=blue]{hyperref}

\begin{document}

\title{Scalar-Induced Gravitational Waves in Full Numerical Relativity: \\ Diagnostics and Gauge Dependence}

\author{Zhuan Ning}
\email{ningzhuan17@mails.ucas.ac.cn}
\affiliation{School of Fundamental Physics and Mathematical Sciences, Hangzhou Institute for Advanced Study, UCAS, Hangzhou 310024, China}
\affiliation{Institute of Theoretical Physics, Chinese Academy of Sciences, Beijing 100190, China}
\affiliation{University of Chinese Academy of Sciences, Beijing 100049, China}

\author{Xiang-Xi Zeng}
\email{zengxiangxi@sjtu.edu.cn}
\affiliation{State Key Laboratory of Dark Matter Physics, Tsung-Dao Lee Institute and School of Physics and Astronomy, Shanghai Jiao Tong University, Shanghai 201210, China}
\affiliation{Key Laboratory for Particle Astrophysics and Cosmology (MOE), and Shanghai Key Laboratory for Particle Physics and Cosmology, Shanghai Jiao Tong University, Shanghai 201210, China}

\author{Rong-Gen Cai}
\email{caironggen@nbu.edu.cn}
\affiliation{Institute of Fundamental Physics and Quantum Technology, \& School of Physical Science and Technology, Ningbo University, Ningbo 315211, China}

\author{Shao-Jiang Wang}
\email{schwang@itp.ac.cn}
\affiliation{Institute of Theoretical Physics, Chinese Academy of Sciences, Beijing 100190, China}
\affiliation{Asia Pacific Center for Theoretical Physics (APCTP), Pohang 37673, Korea}

\begin{abstract}
    We develop a numerical-relativity framework for computing scalar-induced gravitational waves (SIGWs) in full general relativity (GR), without truncating the dynamics at a finite perturbative order. We evolve the Einstein equations coupled to a radiation fluid from superhorizon curvature perturbations through horizon reentry and fully nonlinear gravitational-wave generation. Focusing on Gaussian curvature perturbations with a lognormal power spectrum, we compare two methods of extracting the gravitational-wave signal in full numerical relativity: metric-perturbation extraction and direct transverse-traceless projection of the conformal trace-free extrinsic curvature. We also consider different gauge choices, including geodesic slicing and variants of $1 + \log$ slicing with zero or nonzero shift. With suitably chosen $1 + \log$ slicing and vanishing shift, the two extraction methods agree closely and recover the standard second-order prediction in the weak-amplitude limit. By contrast, geodesic slicing can produce large artificial enhancements. These comparisons support the robustness of the nonlinear spectral changes found in full GR. At fixed integrated amplitude, broadening the primordial spectrum reduces the contrast of higher acoustic resonances and weakens the dominant-peak suppression, while the suppression of integrated spectral power is much less sensitive to the width.
\end{abstract}

\maketitle

\section{Introduction}

Inflation provides a natural mechanism for generating primordial curvature perturbations, which seed structure formation in the Universe. While observations of the cosmic microwave background (CMB) and large-scale structure tightly constrain these perturbations on relatively large scales, their properties on much smaller scales remain less directly constrained~\cite{Bernardeau:2001qr,Planck:2018jri,Planck:2018vyg}. Sufficiently enhanced small-scale curvature perturbations can produce primordial black holes (PBHs) via gravitational collapse of rare, large peaks~\cite{Carr:1974nx,Sasaki:2018dmp,Carr:2020gox,Ning:2026nfs}, while simultaneously sourcing a stochastic background of scalar-induced gravitational waves (SIGWs) through nonlinear couplings of scalar perturbations~\cite{Ananda:2006af,Baumann:2007zm,Kohri:2018awv,Yuan:2021qgz,Domenech:2021ztg}. These complementary signatures offer a means of probing primordial perturbations and inflationary dynamics on small scales~\cite{Bugaev:2010bb,Allahverdi:2020bys,Kimura:2021sqz,Wang:2022nml,Assadullahi:2009jc,Inomata:2018epa,Romero-Rodriguez:2021aws,NANOGrav:2023hvm,KAGRA:2025swt}. In particular, the recent evidence for a stochastic gravitational-wave background reported by several pulsar timing array (PTA) collaborations~\cite{NANOGrav:2023gor,EPTA:2023fyk,Reardon:2023gzh,Xu:2023wog} has further motivated investigations of a possible SIGW contribution in the nanohertz frequency range~\cite{Vaskonen:2020lbd,DeLuca:2020agl,Kohri:2020qqd,Domenech:2020ers,Inomata:2020xad,Bhattacharya:2020lhc}, increasing the need for reliable predictions of SIGW spectra.

Standard calculations for SIGWs are typically based on second-order cosmological perturbation theory, in which first-order scalar perturbations source second-order tensor perturbations on a Friedmann--Lema\^itre--Robertson--Walker (FLRW) background~\cite{Ananda:2006af,Baumann:2007zm,Kohri:2018awv}. For Gaussian primordial curvature perturbations with a fixed spectral shape, the resulting gravitational-wave (GW) energy density scales as $\Omega_{\mathrm{GW}}^{(2)} \propto A_\zeta^2$, where $A_\zeta$ characterizes the amplitude of the scalar power spectrum. However, departures from the standard prediction can arise from two distinct effects: primordial non-Gaussianity, which modifies the statistics of the initial scalar perturbations, and higher-order dynamical corrections, which account for additional nonlinear couplings among metric and matter perturbations. Both effects can modify the SIGW spectra, but they probe different aspects of the underlying physics. \footnote{Related studies have investigated GW production from the nonspherical collapse of subcritical curvature peaks~\cite{DeLuca:2019llr}, sound-shell formation and interactions~\cite{Ning:2025ogq,Zeng:2025law,Ning:2025yvj}, and nonlinear structure formation during an early matter-dominated era~\cite{Jedamzik:2010hq,Fernandez:2023ddy,Domenech:2026svk}.}

Primordial non-Gaussianity has been studied extensively in the context of SIGWs. It is common to expand the curvature perturbation around its Gaussian counterpart and introduce local-type non-Gaussianity parameters. Early work incorporated the quadratic non-Gaussianity term (e.g., the $F_{\mathrm{NL}}$ term) and found that it can generate additional spectral features for a narrow primordial spectrum~\cite{Cai:2018dig,Unal:2018yaa,Espinosa:2018eve}. Subsequent studies have included cubic and higher-order non-Gaussianity terms~\cite{Yuan:2020iwf,Adshead:2021hnm,Yuan:2023ofl,Li:2023xtl,Perna:2024ehx,Li:2025met}. We recently proposed a lattice-simulation approach~\cite{Zeng:2025cer}, which allows the non-Gaussianity of the initial curvature perturbation to be incorporated without a finite-order truncation. In that approach, however, the scalar perturbations still evolve linearly and the tensor perturbations are sourced at second order on a prescribed FLRW background~\cite{Zeng:2025cer,Zeng:2025tno,Caravano:2026hca}.

The second direction is to extend the perturbative dynamics beyond second order, even for Gaussian curvature perturbations. In particular, the potentially large perturbation amplitudes relevant to PBH formation ($A_\zeta \sim 10^{-2}$) make it important to assess the validity of the second-order truncation. For narrow primordial spectra, early calculations established that third-order contributions can generate additional power, produce additional peaks, and increase the signal-to-noise ratio for PTA and space-based interferometer observations~\cite{Yuan:2019udt,Zhou:2021vcw,Chang:2022nzu,Chang:2023vjk}. These contributions can also modify the frequency-integrated energy density of SIGWs~\cite{Wang:2023sij,Zhao:2026jax}, which is constrained by big-bang nucleosynthesis and CMB observations~\cite{Smith:2006nka,Assadullahi:2009jc,Moore:2021ibq,Wang:2023sij,Zhao:2026jax}. In the models considered, third-order contributions can become comparable to second-order ones for amplitudes $A_\zeta \sim 10^{-2}$--$10^{-1}$, a range also relevant to SIGW interpretations of the PTA signal.

However, these calculations retain different subsets of the higher-order contributions. Ref.~\cite{Yuan:2019udt} included the cross-correlation between second- and fourth-order tensors using sources constructed from linear scalar perturbations. Refs.~\cite{Zhou:2021vcw,Chang:2022nzu,Chang:2023vjk,Wang:2023sij,Zhao:2026jax} included couplings to induced scalar, vector, and tensor perturbations in the third-order source but did not calculate that cross-correlation. The cross-correlation and the third-order tensor auto-correlation both scale as $A_\zeta^3$ for Gaussian scalar initial conditions, but the cross-correlation need not be positive. The enhancements found in these studies therefore do not determine the sign of the complete correction.

Completing the higher-order calculation remains challenging. The Einstein equations generate increasingly complicated couplings among scalar, vector, and tensor perturbations, while their correlation functions involve a growing number of terms and high-dimensional momentum integrals. Recent diagrammatic methods offer a systematic way to organize these contributions~\cite{Zhou:2024ncc}, but evaluating the resulting spectra remains computationally demanding.

Numerical relativity provides a complementary approach by directly evolving the coupled Einstein--matter system, without truncating the dynamics at a finite perturbative order. In the accompanying Letter~\cite{Ning:2026short}, we present the first simulations of SIGWs in full general relativity (GR) during radiation domination, starting from Gaussian primordial curvature perturbations with a narrow lognormal power spectrum. The simulations recover the standard second-order prediction in the weak-amplitude regime and reveal additional spectral features and dominant-peak suppression at larger amplitudes. A fully nonlinear evolution does not, however, remove the ambiguity in defining and extracting GWs from an inhomogeneous spacetime~\cite{Kou:2021bij,Aurrekoetxea:2024ypv}. To further interpret these results, it is therefore necessary to examine the sensitivity of the extracted spectra to the GW extraction prescription and the gauge choice. In this paper, we provide a detailed description of the numerical framework, the GW diagnostics, and the tests of gauge dependence. We further investigate the dependence of these nonlinear spectral features on the primordial width, extending the narrow-spectrum results of the accompanying Letter.

The remainder of this paper is organized as follows. In Sec.~\ref{sec:numerical-framework}, we describe the Einstein--radiation system, initial conditions, and gauge prescriptions. Section~\ref{sec:gw-diagnostics} introduces the second-order reference evolution and presents and compares the two full-GR extraction methods. We investigate gauge dependence in Sec.~\ref{sec:gauge-dependence} and the influence of the primordial spectral width in Sec.~\ref{sec:spectral-width}. Section~\ref{sec:conclusions} summarizes our results and discusses their implications. The fluid evolution scheme and numerical resolution tests are given in the appendices. Throughout this paper, we use geometric units $G = c = 1$ and metric signature $(-,+,+,+)$. Greek and Latin indices denote spacetime and spatial components, respectively. We denote numerical coordinate time by $\tau$, reserving $t$ and $\eta$ for cosmic and conformal time in a homogeneous spacetime.

\section{Numerical framework}
\label{sec:numerical-framework}

\subsection{Einstein--radiation system}

We write the spacetime metric in the standard $3+1$ form~\cite{Gourgoulhon:2007ue,2008itnr.book.....A,2016nure.book.....S},
\begin{equation}
    \mathrm{d}s^2 = -\alpha^2 \mathrm{d}\tau^2 + \gamma_{ij} \left(\mathrm{d}x^i + \beta^i \mathrm{d}\tau\right) \left(\mathrm{d}x^j + \beta^j \mathrm{d}\tau\right),
\end{equation}
where $\alpha$, $\beta^i$, and $\gamma_{ij}$ are the lapse, shift, and spatial metric. The future-directed unit normal to a constant-$\tau$ slice is $n_\mu = (-\alpha,0,0,0)$, and our sign convention for the extrinsic curvature is
\begin{equation}
    K_{ij} = -\frac{1}{2\alpha} \left(\partial_\tau \gamma_{ij} - \mathcal{L}_\beta \gamma_{ij}\right).
\end{equation}
We evolve the Einstein equations with the Baumgarte--Shapiro--Shibata--Nakamura (BSSN) formulation~\cite{Nakamura:1987zz,Shibata:1995we,Baumgarte:1998te}, whose variables are
\begin{equation}
    \begin{aligned}
        \chi &\equiv \gamma^{-1/3}, \qquad \tilde{\gamma}_{ij} \equiv \chi \gamma_{ij}, \\
        K &\equiv \gamma^{ij}K_{ij}, \qquad \tilde{A}_{ij} \equiv \chi\left(K_{ij} - \frac{1}{3}\gamma_{ij}K\right), \\
        \tilde{\Gamma}^{i} &\equiv \tilde{\gamma}^{jk}\tilde{\Gamma}^{i}{}_{jk},
    \end{aligned}
\end{equation}
with $\gamma \equiv \det(\gamma_{ij})$. We use the standard matter-coupled BSSN evolution equations and do not reproduce them here. Their matter sources are the Eulerian projections
\begin{equation}
    \begin{aligned}
        E &\equiv n_\mu n_\nu T^{\mu\nu}, \\
        S_i &\equiv -\gamma_{i\mu}n_\nu T^{\mu\nu}, \\
        S_{ij} &\equiv \gamma_{i\mu}\gamma_{j\nu}T^{\mu\nu}, \\
        S &\equiv \gamma^{ij}S_{ij}.
    \end{aligned}
\end{equation}
The Hamiltonian and momentum constraints are
\begin{equation}
    \begin{aligned}
        \mathscr{H} &\equiv {}^{(3)}R + K^2 - K_{ij}K^{ij} - 16\pi E = 0, \\
        \mathscr{M}_i &\equiv D_jK^j{}_i - D_iK - 8\pi S_i = 0,
    \end{aligned}
    \label{eq:constraints}
\end{equation}
where ${}^{(3)}R$ and $D_i$ are the Ricci scalar and covariant derivative of $\gamma_{ij}$.

For a radiation-dominated Universe, we describe the matter sector by a perfect fluid with the stress-energy tensor
\begin{equation}
    T^{\mu\nu} = (\rho + p)u^\mu u^\nu + p g^{\mu\nu},
\end{equation}
where $\rho$ is the proper energy density in the fluid rest frame, $p$ is the pressure, and $u^\mu$ is the fluid four-velocity. We adopt a linear barotropic equation of state,
\begin{equation}
    p = \omega \rho,
\end{equation}
and set $\omega = 1 / 3$ to describe the radiation fluid throughout this work. Generalizations to other values of $\omega$ should be straightforward. We decompose the four-velocity as $u^\mu = W(n^\mu + v^\mu)$, with $n_\mu v^\mu = 0$ and
\begin{equation}
    W = (1 - v^2)^{-1/2}, \qquad v^2 \equiv \gamma_{ij}v^iv^j.
\end{equation}
Thus, $v^i$ is the Eulerian three-velocity. The fluid projections become
\begin{equation}
    \begin{aligned}
        E &= (\rho + p)W^2 - p, \\
        S_i &= (\rho + p)W^2 v_i, \\
        S_{ij} &= (\rho + p)W^2 v_i v_j + p \gamma_{ij}.
    \end{aligned}
\end{equation}

We evolve the densitized conserved variables $\mathcal{E} \equiv \sqrt{\gamma}\,E$ and $\mathcal{S}_i \equiv \sqrt{\gamma}\,S_i$ in a flux-conservative formulation~\cite{Yoo:2020lmg,Yoo:2024lhp,Escriva:2024lmm,Escriva:2024aeo,Yoo:2026itl,Ning:2026jkk}. Energy-momentum conservation takes the form
\begin{equation}
    \partial_\tau \boldsymbol{\mathcal{U}} + \partial_j\boldsymbol{\mathcal{F}}^j = \boldsymbol{\mathcal{Q}}, \qquad \boldsymbol{\mathcal{U}} = (\mathcal{E},\mathcal{S}_i),
    \label{eq:fluidconservation}
\end{equation}
with flux components
\begin{equation}
    \begin{aligned}
        \mathcal{F}_{E}^{j} &= \mathcal{E}(\alpha v^j - \beta^j) + \alpha\sqrt{\gamma}\,p v^j, \\
        \mathcal{F}_{S_i}^{j} &= \mathcal{S}_i(\alpha v^j - \beta^j) + \alpha\sqrt{\gamma}\,p\delta_i{}^j,
    \end{aligned}
\end{equation}
and geometric sources
\begin{equation}
    \begin{aligned}
        \mathcal{Q}_{E} &= \alpha\sqrt{\gamma}\,S^{ij}K_{ij} - \sqrt{\gamma}\,S^i\partial_i\alpha, \\
        \mathcal{Q}_{S_i} &= -\mathcal{E}\,\partial_i\alpha + \mathcal{S}_j\partial_i\beta^j + \frac{1}{2}\alpha\sqrt{\gamma}\,S^{jk}\partial_i\gamma_{jk}.
    \end{aligned}
\end{equation}

The primitive variables $(\rho,v^i)$ are not evolved independently, but are recovered from the updated conserved variables before each evaluation of the evolution equations, using the analytic conversion available for a linear barotropic equation of state. We discretize Eq.~\eqref{eq:fluidconservation} using WENO-Z5 primitive reconstruction~\cite{2008JCoPh.227.3191B} and an HLLE numerical flux~\cite{1988SJNA...25..294E}. Further details of the numerical scheme are described in Appendix~\ref{app:fluid}.

\subsection{Cosmological initial conditions}

For the initial data, we specify the superhorizon curvature perturbation by a statistically homogeneous and isotropic Gaussian curvature field $\zeta(\boldsymbol{x})$. Our Fourier and power-spectrum conventions are
\begin{equation}
    \begin{aligned}
        \zeta(\boldsymbol{x}) &= \int \frac{\mathrm{d}^3k}{(2\pi)^3}\,\zeta_{\boldsymbol{k}}e^{i\boldsymbol{k}\cdot\boldsymbol{x}}, \\
        \left\langle \zeta_{\boldsymbol{k}}\zeta_{\boldsymbol{k}'} \right\rangle_{\mathrm{ens}} &= (2\pi)^3\delta^{(3)}(\boldsymbol{k} + \boldsymbol{k}')P_\zeta(k), \\
        \mathcal{P}_\zeta(k) &\equiv \frac{k^3}{2\pi^2}P_\zeta(k).
    \end{aligned}
\end{equation}
Here, $\langle\cdot\rangle_{\mathrm{ens}}$ denotes an ensemble average. We adopt the lognormal dimensionless spectrum
\begin{equation}
    \mathcal{P}_\zeta(k) = \frac{A_\zeta}{\sqrt{2\pi}\,\sigma_\zeta}\exp\!\left[-\frac{\ln^2(k/k_\star)}{2\sigma_\zeta^2}\right],
\end{equation}
where $k_\star$ and $\sigma_\zeta$ set the characteristic scale and logarithmic width. The normalization is $A_\zeta = \int\mathcal{P}_\zeta(k)\,\mathrm{d}\ln k$. At fixed resolution and width, the amplitude scan uses the same Gaussian realization, scaled by $\sqrt{A_\zeta}$.

With the superhorizon curvature perturbation $\zeta(\boldsymbol{x})$ specified, we construct the initial geometry from the growing-mode long-wavelength solution in constant-mean-curvature slicing and normal threading~\cite{Shibata:1999zs,Harada:2015yda}, then obtain the initial fluid variables from the Hamiltonian and momentum constraints, following the same prescription as Refs.~\cite{Yoo:2024lhp,Ning:2026jkk}.

\subsection{Cosmological gauge conditions}

We first write the analytic reference FLRW solution in terms of the cosmic time $t$ and the conformal time $\eta$, with the initial scale factor normalized to unity and initial Hubble rate $H_0$. For the radiation-dominated Universe, the cosmic-time reference is
\begin{equation}
    a_{\mathrm{ref}}(t) = (2H_0t)^{1/2}, \quad t_{\mathrm{ini}} = (2H_0)^{-1}, \quad H_{\mathrm{ref}} = \frac{H_0}{a_{\mathrm{ref}}^2},
\end{equation}
whereas the conformal-time reference is
\begin{equation}
    \begin{aligned}
        a_{\mathrm{ref}}(\eta) &= H_0\eta, \qquad \eta_{\mathrm{ini}} = H_0^{-1}, \\
        H_{\mathrm{ref}} &= \frac{H_0}{a_{\mathrm{ref}}^2}, \qquad \mathcal{H}_{\mathrm{ref}} = \frac{H_0}{a_{\mathrm{ref}}}
    \end{aligned}
    \label{eq:conformalreference}
\end{equation}
In both cases, $K_{\mathrm{ref}} = -3H_{\mathrm{ref}}$.

We then choose the gauge conditions for the full-GR simulations. The simplest gauge condition we consider here is the geodesic slicing, or synchronous gauge, which simply sets the lapse $\alpha = 1$ and has a vanishing shift.

Another widely used lapse condition is the cosmological version of the $1+\log$ slicing condition~\cite{Zilhao:2012bb,Yoo:2013yea,Giblin:2019nuv},
\begin{equation}
    (\partial_\tau - \beta^i\partial_i)\alpha = -\mu_L\alpha(K - K_{\mathrm{ref}}),
    \label{eq:cosmicslicing}
\end{equation}
where $\mu_L$ controls the response to departures from the reference expansion. For a homogeneous FLRW solution initialized with $\alpha = 1$, the lapse remains unity, so that $\tau$ agrees with cosmic time. In Ref.~\cite{Ning:2026jkk}, a conformal-time version of the $1+\log$ slicing condition was used,
\begin{equation}
    (\partial_\tau - \beta^i\partial_i)\alpha = \mathcal{H}_{\mathrm{ref}}\alpha - \mu_L a_{\mathrm{ref}}\alpha(K - K_{\mathrm{ref}}).
    \label{eq:conformalslicing}
\end{equation}
The homogeneous solution is now $\alpha = a_{\mathrm{ref}}$, so $\tau$ agrees with conformal time.

For the shift condition, we consider both vanishing shift and a nonadvective Gamma-driver~\cite{Alcubierre:2002kk,vanMeter:2006vi},
\begin{equation}
    \begin{aligned}
        \partial_\tau\beta^i &= b B^i, \\
        \partial_\tau B^i &= \partial_\tau\tilde{\Gamma}^i - \eta_\Gamma B^i,
    \end{aligned}
\end{equation}
where $B^i$ is an auxiliary driver field. For the cosmic-time gauge~\eqref{eq:cosmicslicing}, we use the cosmologically scaled driver to allow growing time steps~\cite{Ning:2026jkk},
\begin{equation}
    b(\tau) = \frac{b_0}{a_{\mathrm{ref}}^2}, \qquad \eta_\Gamma(\tau) = \frac{\eta_{\Gamma,0}}{a_{\mathrm{ref}}}.
\end{equation}
The conformal-time driver uses standard constant coefficients $b$ and $\eta_\Gamma$. Our baseline simulations use Eq.~\eqref{eq:conformalslicing} with $\mu_L = 4$ and vanishing shift. We vary $\mu_L$ and test other gauge choices in Sec.~\ref{sec:gauge-dependence}.

\subsection{Numerical implementation}

We implement the numerical scheme in the open-source numerical-relativity code \textsc{GRChombo}~\cite{Clough:2015sqa,Radia:2021smk,Andrade:2021rbd}. Specifically, we incorporate the flux-conservative fluid scheme described above into the existing BSSN evolution infrastructure. We discretize the BSSN equations and the spatial derivatives in the fluid source terms with fourth-order finite differences and update the fluid conserved variables through numerical fluxes at cell faces. We integrate the coupled system in time using the method of lines and the classical fourth-order Runge--Kutta scheme. We do not add Kreiss--Oliger dissipation in the simulations here.

In this work, the simulations use a uniform Cartesian grid with periodic boundaries in all three directions. We also disable adaptive mesh refinement. The baseline simulations use $N^3 = 512^3$ grid points, with a cubic domain of side length $L = 2\pi$.

We limit the coordinate-time step using both a grid spacing and the expansion scale of the analytic reference. In the cosmic-time gauge, the prescription is
\begin{equation}
    \Delta\tau = \min\!\left(C_{\mathrm{CFL}}a_{\mathrm{ref}}\Delta x,\frac{C_H}{H_{\mathrm{ref}}}\right),
\end{equation}
whereas in the conformal-time gauge it is
\begin{equation}
    \Delta\tau = \min\!\left(C_{\mathrm{CFL}}\Delta x,\frac{C_H}{\mathcal{H}_{\mathrm{ref}}}\right).
\end{equation}
We use $C_{\mathrm{CFL}} = 0.25$ and $C_H = 0.01$ in the baseline simulations. The expansion limiter is especially important at early times, when a step chosen from the grid spacing alone can poorly resolve the rapidly evolving homogeneous background.

Unless otherwise specified, we adopt the following fiducial initial-data parameters:
\begin{equation}
    H_0 = 100, \qquad k_\star = 20, \qquad \sigma_\zeta = 0.05.
\end{equation}
The baseline final reference time satisfies $k_\star\eta_{\mathrm{ref},f} = 40\pi$. Broader primordial spectra and alternative parameters are introduced in the corresponding comparisons.

\section{Gravitational-wave diagnostics}
\label{sec:gw-diagnostics}

\subsection{Second-order reference evolution}

We first describe the second-order reference evolution and the extraction of the GW spectrum on a fixed FLRW background. The standard semianalytic spectra of SIGWs are ensemble and late-time wave-averaged predictions. We compute these spectra using \textsc{SIGWfast}~\cite{Witkowski:2022mtg}. To distinguish nonlinear spectral changes from realization fluctuations and finite-time effects, we also evolve the corresponding second-order perturbation equations on an FLRW background with the same sampled curvature field as initial data and compare the spectra at the same reference epoch. This provides a realization-matched perturbative reference in addition to the semianalytic prediction.

For the second-order reference, we evolve the linear scalar potential $\Phi$ and a quadratically sourced tensor on the analytic FLRW background. In Newtonian gauge, the scalar and tensor sectors retained in this calculation can be written as
\begin{equation}
    \begin{aligned}
        \mathrm{d}s^2 &= -a_{\mathrm{ref}}^2(1 + 2\Phi)\,\mathrm{d}\eta_{\mathrm{ref}}^2 \\
        &\quad + a_{\mathrm{ref}}^2\left[(1 - 2\Phi)\delta_{ij} + h_{ij}\right]\mathrm{d}x^i\mathrm{d}x^j.
    \end{aligned}
    \label{eq:secondorder-metric}
\end{equation}
Here $\Phi$ is first order and $h_{ij}$ is the second-order tensor perturbation. In radiation domination, the equations in reference conformal time are
\begin{equation}
    \begin{aligned}
        \Phi'' + 4\mathcal{H}_{\mathrm{ref}}\Phi' - \frac{1}{3}\nabla^2\Phi &= 0, \\
        h_{ij}'' + 2\mathcal{H}_{\mathrm{ref}}h_{ij}' - \nabla^2 h_{ij} &= 2\Sigma_{ij},
    \end{aligned}
    \label{eq:secondorderevolution}
\end{equation}
where a prime denotes $\mathrm{d}/\mathrm{d}\eta_{\mathrm{ref}}$ and $\nabla^2$ is the flat-space Laplacian. The source is given by~\cite{Ananda:2006af,Baumann:2007zm,Kohri:2018awv}
\begin{equation}
    \begin{aligned}
        \Sigma_{ij} &= -4\Phi\partial_i\partial_j\Phi - 2\partial_i\Phi\partial_j\Phi \\
        &\quad + \frac{1}{\mathcal{H}_{\mathrm{ref}}^2}\partial_i\!\left(\Phi' + \mathcal{H}_{\mathrm{ref}}\Phi\right) \partial_j\!\left(\Phi' + \mathcal{H}_{\mathrm{ref}}\Phi\right).
    \end{aligned}
\end{equation}
We set $\Phi = 2\zeta/3$, $\Phi' = 0$, and $h_{ij} = h_{ij}' = 0$ initially~\cite{Zeng:2025cer}. Second-order calculations use the same periodic grid, fourth-order derivative operators, Runge--Kutta integrator, and reference time-step prescription as the full-GR simulations.

In Eq.~\eqref{eq:secondorderevolution}, $h_{ij}$ is an auxiliary unprojected tensor. After evolution, we project the auxiliary tensor onto its transverse-traceless (TT) part in Fourier space,
\begin{equation}
    \begin{aligned}
        \widehat{h}_{ij}^{\mathrm{TT}} &= \Lambda_{ij,lm}\widehat{h}_{lm}, \\
        \Lambda_{ij,lm} &= P_{il}P_{jm} - \frac{1}{2}P_{ij}P_{lm}, \\
        P_{ij} &= \delta_{ij} - \frac{k_i k_j}{k^2}.
    \end{aligned}
    \label{eq:tt-projector}
\end{equation}
Here, a hat denotes the box Fourier transform, $\widehat{h}_{ij}(\boldsymbol{k}) = \int_{L^3}h_{ij}(\boldsymbol{x})e^{-i\boldsymbol{k}\cdot\boldsymbol{x}}\,\mathrm{d}^3x$. The transversality, trace, and contractions are defined with respect to the flat reference metric $\delta_{ij}$. On the lattice, we replace the wave vector in Eq.~\eqref{eq:tt-projector} by the symbol of our fourth-order centered derivative~\cite{Figueroa:2011ye},
\begin{equation}
    k_{L,i} = \frac{8\sin(k_i\Delta x) - \sin(2k_i\Delta x)}{6\Delta x},
\end{equation}
so that $\partial_i \rightarrow i k_{L,i}$.

To compute the GW spectrum, we denote the time derivative of the second-order tensor perturbation by
\begin{equation}
    \mathcal{D}_{ij}^{(2)} \equiv \dot{h}_{ij} = h_{ij}'/a_{\mathrm{ref}},
\end{equation}
where a dot denotes a derivative with respect to the reference cosmic time $t$. Using the conventional short-wavelength GW energy estimator~\cite{Isaacson:1968zza} gives
\begin{equation}
    \rho_{\mathrm{GW}}^{(2)} = \frac{1}{32\pi}\left\langle \mathcal{D}_{ij}^{(2),\mathrm{TT}}\mathcal{D}_{ij}^{(2),\mathrm{TT}}\right\rangle_c,
\end{equation}
where $\langle X\rangle_c \equiv \frac{1}{L^3}\int X\,\mathrm{d}^3x$. Normalizing the spectral energy density by $\rho_{c,\mathrm{ref}} = 3H_{\mathrm{ref}}^2/(8\pi)$ gives
\begin{equation}
    \begin{aligned}
        \Omega_{\mathrm{GW}}^{(2)}(k) &\equiv \frac{1}{\rho_{c,\mathrm{ref}}}\frac{\mathrm{d}\rho_{\mathrm{GW}}^{(2)}}{\mathrm{d}\ln k} \\
        &= \frac{k^3}{24\pi^2 L^3 H_{\mathrm{ref}}^2}\int\frac{\mathrm{d}\Omega_k}{4\pi}\sum_{i,j}\left|\widehat{\mathcal{D}}_{ij}^{(2),\mathrm{TT}}(\boldsymbol{k})\right|^2,
    \end{aligned}
    \label{eq:gw-continuum-spectrum}
\end{equation}
where $\mathrm{d}\Omega_k$ is the solid-angle element at fixed $k$. The second-order spectrum scales as $A_\zeta^2$ at fixed realization.

\subsection{Metric-perturbation-based extraction}

In full-GR simulations, there is no unique definition of GWs in an arbitrary inhomogeneous spacetime~\cite{Aurrekoetxea:2024ypv}. Two prescriptions have been proposed for extracting GWs from cosmological numerical-relativity simulations: one based on the metric perturbation~\cite{Kou:2021bij} and the other on the conformal trace-free extrinsic curvature~\cite{Bastero-Gil:2010tpb,Adshead:2023mvt,Benedix:2026zot}.

To compute the metric perturbation, we first need to define a background. An inhomogeneous spacetime does not provide a unique FLRW background. For a scalar $X$, we define the proper-volume average and global scale factor as\footnote{Our background definition differs from that of Ref.~\cite{Kou:2021bij}, which uses the spatial average of the local conformal scale factor, $\chi^{-1/2}$ in our convention, rather than a scale factor defined by the total proper volume.}
\begin{equation}
    \begin{aligned}
        a_V &\equiv \left(\frac{V}{L^3}\right)^{1/3}, \qquad V \equiv \int \sqrt{\gamma}\,\mathrm{d}^3x, \\ \langle X\rangle_V &\equiv \frac{1}{V}\int X\sqrt{\gamma}\,\mathrm{d}^3x.
    \end{aligned}
\end{equation}
This volume-based definition provides a geometrically motivated global scale factor for the periodic numerical domain~\cite{Buchert:1999er,Bentivegna:2015flc}. With periodic boundaries, the integrated shift-divergence term vanishes, giving the coordinate-time volume expansion rate
\begin{equation}
    \mathcal{H}_V \equiv \frac{1}{a_V}\frac{\mathrm{d}a_V}{\mathrm{d}\tau} = -\frac{1}{3}\langle\alpha K\rangle_V.
\end{equation}
We introduce the time variable $t_V$ through $\mathrm{d}t_V = \langle\alpha\rangle_V\mathrm{d}\tau$, which agrees with cosmic time in the homogeneous limit. The volume expansion rate with respect to this time is
\begin{equation}
    H_V \equiv \frac{1}{a_V}\frac{\mathrm{d}a_V}{\mathrm{d}t_V} = \frac{\mathcal{H}_V}{\langle\alpha\rangle_V} = -\frac{\langle\alpha K\rangle_V}{3\langle\alpha\rangle_V}.
\end{equation}
We distinguish the volume-based quantities measured from each numerical slice from the analytic reference used in the gauge conditions.

Using the global scale factor defined above, we separate the spatial metric into an isotropic reference and a dimensionless perturbation,
\begin{equation}
    \gamma_{ij} = a_V^2(\delta_{ij} + q_{ij}), \qquad q_{ij} \equiv \frac{\gamma_{ij}}{a_V^2} - \delta_{ij}.
\end{equation}
We compute the coordinate-time derivative of $q_{ij}$ directly from the ADM kinematic relation,
\begin{equation}
    \partial_\tau q_{ij} = \frac{1}{a_V^2}\left[-2\alpha K_{ij} + \mathcal{L}_\beta\gamma_{ij} - 2\mathcal{H}_V\gamma_{ij}\right],
    \label{eq:metric-qdot}
\end{equation}
where
\begin{equation}
    \mathcal{L}_\beta\gamma_{ij} = \beta^k\partial_k\gamma_{ij} + \gamma_{kj}\partial_i\beta^k + \gamma_{ik}\partial_j\beta^k.
\end{equation}
The last term in Eq.~\eqref{eq:metric-qdot} removes the time dependence of the volume background.

To express the derivative in the averaged clock $t_V$, we write
\begin{equation}
    \mathcal{D}_{ij}^{\mathrm{met}} \equiv \frac{\partial_\tau q_{ij}}{\langle\alpha\rangle_V} = \frac{\partial q_{ij}}{\partial t_V}.
    \label{eq:metric-kinetic-tensor}
\end{equation}
In the homogeneous cosmic-time limit, $\langle\alpha\rangle_V = 1$, while in the homogeneous conformal-time limit, $\langle\alpha\rangle_V = a_V$. The prescription therefore recovers the usual cosmic-time tensor derivative in both limits.

We apply the same TT projection and shell averaging as in the second-order calculation, replacing $\mathcal{D}_{ij}^{(2)}$ by $\mathcal{D}_{ij}^{\mathrm{met}}$ and $H_{\mathrm{ref}}$ by $H_V$ in Eq.~\eqref{eq:gw-continuum-spectrum}. The critical density is therefore $\rho_{c,V} = 3H_V^2/(8\pi)$, and the spectrum is
\begin{equation}
    \Omega_{\mathrm{GW}}^{\mathrm{met}}(k) = \frac{k^3}{24\pi^2 L^3 H_V^2}\int\frac{\mathrm{d}\Omega_k}{4\pi}\sum_{i,j}\left|\widehat{\mathcal{D}}_{ij}^{\mathrm{met},\mathrm{TT}}(\boldsymbol{k})\right|^2.
\end{equation}

\subsection{Extrinsic-curvature-based extraction}

The trace-free extrinsic curvature describes the anisotropic part of the deformation of a spatial slice. In our conventions, the physical and conformal tensors are related by
\begin{equation}
    A_{ij} \equiv K_{ij} - \frac{1}{3}\gamma_{ij}K = \frac{\tilde{A}_{ij}}{\chi}.
\end{equation}
For zero shift, the BSSN kinematic equation gives
\begin{equation}
    \partial_\tau\tilde{\gamma}_{ij} = -2\alpha\tilde{A}_{ij}.
\end{equation}
We therefore define
\begin{equation}
    \mathcal{D}_{ij}^{\tilde{A}} \equiv -2\tilde{A}_{ij}.
    \label{eq:conformal-a-tensor}
\end{equation}
We obtain $\Omega_{\mathrm{GW}}^{\tilde{A}}$ by replacing $\mathcal{D}_{ij}^{\mathrm{met}}$ with $\mathcal{D}_{ij}^{\tilde{A}}$ in the metric-perturbation-based spectrum, keeping the same projection, shell averaging, and normalization by $H_V$. The field $\tilde{A}_{ij}$ requires neither a background scale factor nor a time derivative of that background. Nevertheless, it also depends on the slicing and coordinates.

\subsection{Comparisons of extraction prescriptions}

\begin{figure*}[htbp]
    \centering
    \includegraphics[width=0.95\linewidth]{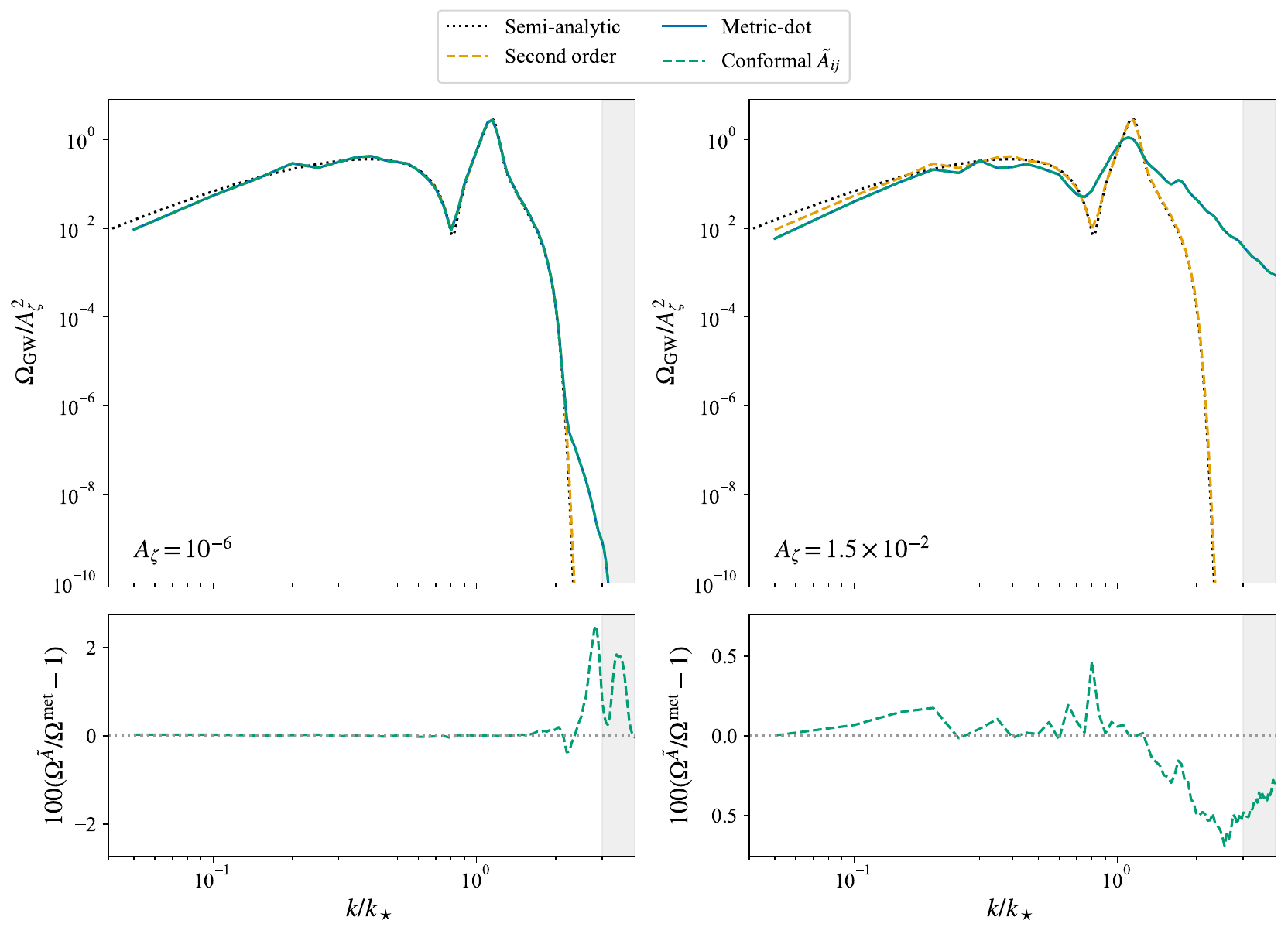}
    \caption{Comparison of metric-perturbation-based and direct extrinsic-curvature extraction for the baseline simulations. The left and right columns correspond to $A_\zeta = 10^{-6}$ and $1.5\times10^{-2}$, respectively. In the top row, the blue solid and green dashed curves show the metric and conformal $\tilde{A}_{ij}$ spectra. The orange dashed and black dotted curves show the realization-matched numerical second-order result and the semianalytic prediction. The bottom row shows the percentage difference $100[\Omega_{\mathrm{GW}}^{\tilde{A}}/\Omega_{\mathrm{GW}}^{\mathrm{met}} - 1]$. The shaded region, $k/k_\star > 3$, is displayed but excluded from main quantitative statements throughout this work.}
    \label{fig:gw-extraction-comparison}
\end{figure*}

For baseline simulations with representative weak and strong primordial amplitudes, $A_\zeta = 10^{-6}$ and $1.5\times10^{-2}$, we compare the two extraction prescriptions for $\Omega_{\mathrm{GW}}$. Fig.~\ref{fig:gw-extraction-comparison} shows the spectra and their relative differences. At $A_\zeta = 10^{-6}$, the two full-GR prescriptions are nearly indistinguishable over the infrared and dominant resonance, where they also closely follow the realization-matched second-order spectrum. Their relative differences remain below a few percent over $0.05 \leq k/k_\star \leq 3$.

At $A_\zeta = 1.5\times10^{-2}$, both prescriptions recover the same reduced dominant resonance and extended high-frequency tail, with sub-percent differences throughout the reporting band. The departure from second order is much larger than the separation between the two extraction curves: changing the projected tensor does not remove either the peak suppression or the high-frequency enhancement.

These comparisons support using the metric-perturbation estimator as the principal diagnostic, with direct extrinsic-curvature extraction as a complementary check. In particular, the strong-amplitude spectral changes persist when the projected input has no explicit scale-factor normalization or background time derivative.

\section{Gauge dependence of gravitational-wave spectra}
\label{sec:gauge-dependence}

Beyond linear order, TT tensor perturbations are generally gauge dependent~\cite{Matarrese:1997ay,Hwang:2017oxa,Tomikawa:2019tvi,Inomata:2019yww,Domenech:2020xin,Ali:2020sfw,DeLuca:2019ufz,Yuan:2019fwv,Lu:2020diy,Yuan:2025seu,Domenech:2025ccu}, although late-time radiative spectra can agree between suitable gauges once the scalar sources have decayed. We now investigate the dependence of the nonperturbative GW spectra on the slicing and spatial threading. We use the second-order reference to test the weak-amplitude limit and compare neighboring gauge choices to assess the stability of the nonlinear results. We retain the baseline setup apart from the gauge variations specified below.

\subsection{Dependence on the lapse coefficient}

\begin{figure*}[htbp]
    \centering
    \includegraphics[width=0.95\linewidth]{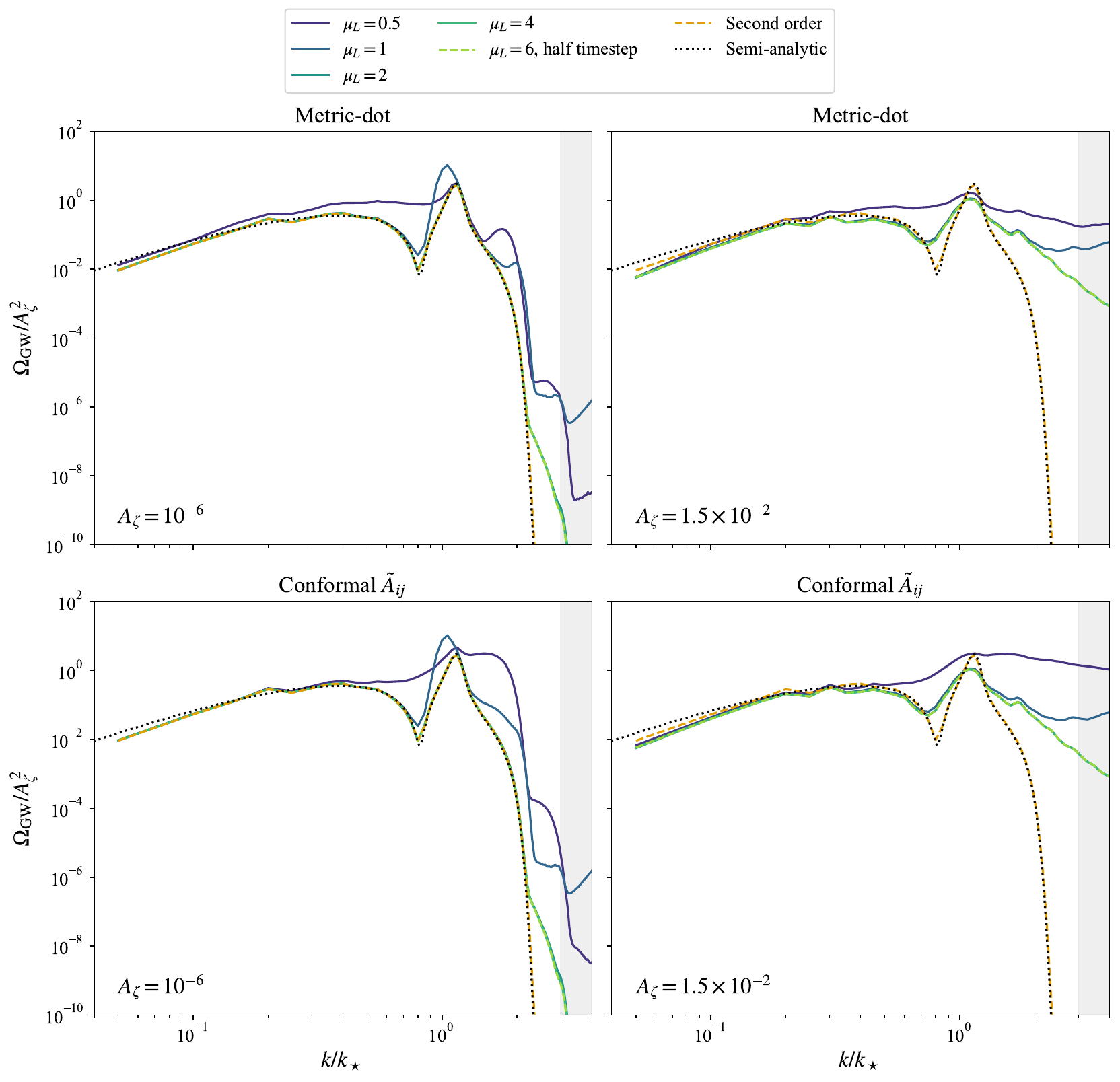}
    \caption{Dependence of the extracted GW spectrum on the lapse coefficient $\mu_L$ in conformal-time slicing, with other settings fixed to the baseline. The left and right columns show $A_\zeta = 10^{-6}$ and $1.5\times10^{-2}$, respectively. The top and bottom rows use the metric and direct conformal $\tilde{A}_{ij}$ prescriptions. Colors distinguish $\mu_L = 0.5$, $1$, $2$, $4$, and $6$. The dashed $\mu_L = 6$ curves use half the baseline time-step coefficients. The orange dashed and black dotted curves show the numerical second-order spectrum and the semianalytic prediction.}
    \label{fig:gauge-lapse-dependence}
\end{figure*}

Fig.~\ref{fig:gauge-lapse-dependence} compares the conformal-time slicing condition in Eq.~\eqref{eq:conformalslicing} for $\mu_L = 0.5$, $1$, $2$, $4$, and $6$. For numerical stability, the $\mu_L = 6$ simulations use half the baseline time-step coefficients, $C_{\mathrm{CFL}} = 0.125$ and $C_H = 0.005$.

At $A_\zeta = 10^{-6}$, the $\mu_L = 2$, $4$, and $6$ spectra closely follow one another from the infrared through the dominant resonance. For either extraction, their deviations from the $\mu_L = 4$ curve remain at the few-percent level over $0.05 \leq k/k_\star \leq 1.4$. The infrared and principal resonance therefore show weak sensitivity to the lapse coefficient in this range.

Smaller lapse coefficients give qualitatively different results even at this weak amplitude. For $\mu_L = 1$, an excess appears near the dominant resonance and extends toward higher wave numbers. For $\mu_L = 0.5$, the distortion is broader and the two extraction prescriptions separate visibly.

At $A_\zeta = 1.5\times10^{-2}$, the $\mu_L = 2$, $4$, and $6$ curves again agree within a few percent throughout $0.05 \leq k/k_\star \leq 3$ for either extraction. The suppressed dominant resonance and extended high-frequency contribution persist across these slicing choices. Smaller lapse coefficients produce a larger high-frequency contribution, with a broad excess and substantial separation between the prescriptions at $\mu_L = 0.5$. Thus, the baseline $\mu_L = 4$ lies in a region where the principal nonlinear spectral features are stable under changes of the lapse response.

\subsection{Spatial threading and geodesic slicing}

\begin{figure*}[htbp]
    \centering
    \includegraphics[width=0.95\linewidth]{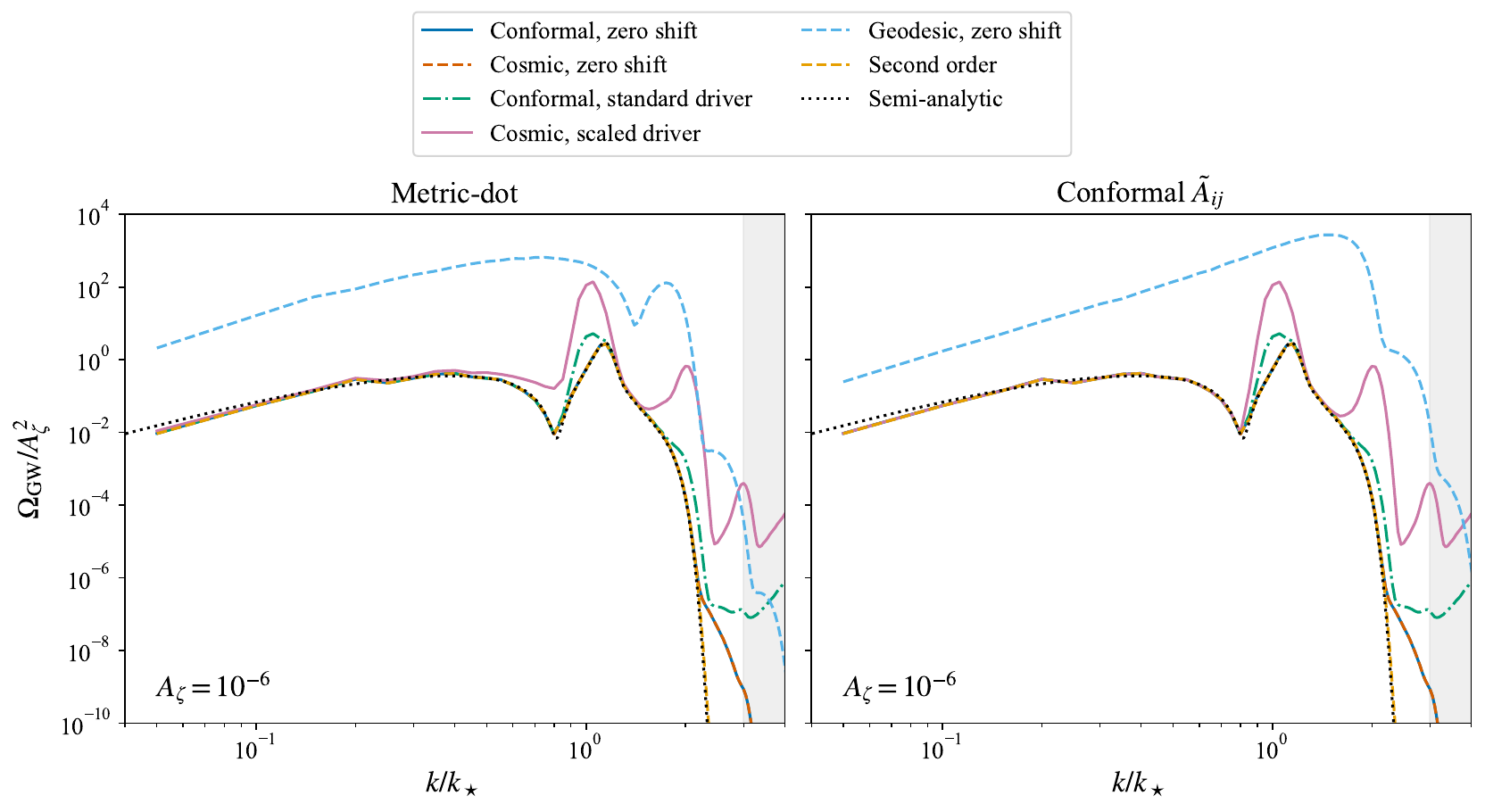}
    \caption{Dependence on slicing and spatial threading at $A_\zeta = 10^{-6}$, with other settings fixed to the baseline. The left and right panels use the metric and direct conformal $\tilde{A}_{ij}$ estimators. The blue solid and vermilion dashed curves show the conformal-time and cosmic-time zero-shift prescriptions. The green dash-dotted and purple solid curves use the standard conformal-time and scaled cosmic-time Gamma-drivers, respectively, with initial coefficients $b = 3/4$ and $\eta_\Gamma = 1$. The sky-blue dashed curve shows geodesic slicing. Each full-GR spectrum uses its measured $H_V$. The orange dashed and black dotted curves show the numerical second-order and semianalytic references.}
    \label{fig:gauge-slicing-threading}
\end{figure*}

Fig.~\ref{fig:gauge-slicing-threading} compares five gauge prescriptions at $A_\zeta = 10^{-6}$. In addition to the conformal-time, zero-shift baseline, we include cosmic-time slicing with zero shift, the conformal-time standard Gamma-driver with $b = 3/4$ and $\eta_\Gamma = 1$, and the cosmic-time scaled driver with $b_0 = 3/4$ and $\eta_{\Gamma,0} = 1$. The fifth prescription is geodesic slicing with $\alpha = 1$ and $\beta^i = 0$, for which we set the initial lapse to unity and keep it fixed.

We compare the simulations near the common analytic reference epoch, using $\eta_{\mathrm{ref}} = \tau$ for conformal-time evolution and $\eta_{\mathrm{ref}} = \sqrt{2H_0\tau}/H_0$ for cosmic-time evolution.

With zero shift and $\mu_L = 4$, the cosmic-time and conformal-time spectra nearly overlap for both estimators. Their differences remain at the percent level or below within the reporting band. The two reference-time prescriptions therefore give consistent spectra in the zero-shift setup.

Activating the Gamma driver changes the spectrum substantially. For both the conformal-time and cosmic-time drivers, the infrared remains close to the baseline, but an excess develops around the resonance and on its high-frequency side. The two diagnostics agree closely in these driver tests despite their large departures from the second-order reference.

Geodesic slicing produces the largest departure, with a pronounced separation between the diagnostics. This result is consistent with Ref.~\cite{Kou:2021bij}, which found that gauge modes in geodesic slicing can produce large artificial enhancements in the GW spectrum, while suitably chosen $1 + \log$ slicing reduces their contribution.

The recovery of the perturbative reference, the agreement between the zero-shift cosmic-time and conformal-time prescriptions, and the weak sensitivity around $\mu_L = 4$ support the baseline conformal-time, zero-shift gauge. In this setup, the nonlinear spectral reshaping persists under nearby changes of the lapse coefficient.

\section{Effects of the primordial-spectrum width}
\label{sec:spectral-width}

After establishing the baseline gauge and extraction prescriptions, we now examine the dependence of the GW spectra on the primordial width. We compare lognormal widths $\sigma_\zeta = 0.05$, $0.1$, $0.2$, and $0.3$, using ten common amplitudes in the range $10^{-6} \leq A_\zeta \leq 10^{-2}$. Since $A_\zeta = \int\mathcal{P}_\zeta(k)\,\mathrm{d}\ln k$, increasing the width at fixed $A_\zeta$ spreads the primordial power over a broader interval while reducing the peak height. Apart from the primordial width, we retain the baseline setup and use metric-perturbation-based extraction.

\subsection{Broadening and overlap of acoustic resonances}

\begin{figure*}[htbp]
    \centering
    \includegraphics[width=0.95\linewidth]{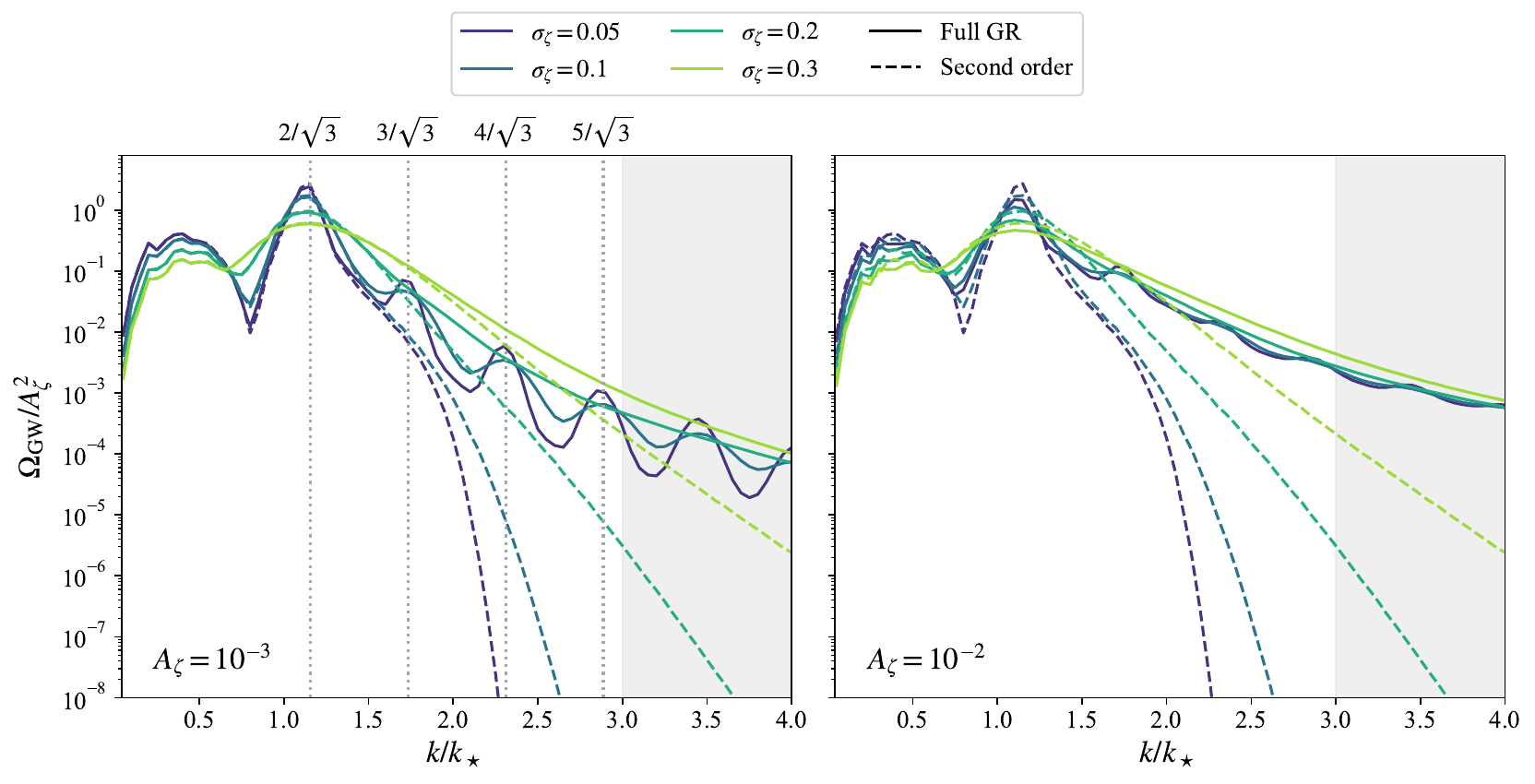}
    \caption{Dependence of the GW spectral shape on the lognormal primordial width, with other settings fixed to the baseline. The left and right panels show $A_\zeta = 10^{-3}$ and $10^{-2}$, respectively. Colors distinguish $\sigma_\zeta = 0.05$, $0.1$, $0.2$, and $0.3$. Solid curves show the metric-perturbation-based full-GR spectra, and dashed curves show the corresponding numerical second-order spectra. All spectra are divided by $A_\zeta^2$, with wave number plotted linearly. The dotted vertical guides in the left panel mark $k/k_\star = n/\sqrt{3}$ for $n = 2,\ldots,5$.}
    \label{fig:primordial-width-spectra}
\end{figure*}

Fig.~\ref{fig:primordial-width-spectra} compares the normalized spectra at $A_\zeta = 10^{-3}$ and $10^{-2}$. The dashed curves show that broadening the primordial spectrum also broadens and lowers the dominant second-order resonance and makes its high-frequency decline less abrupt.

At $A_\zeta = 10^{-3}$, the $\sigma_\zeta = 0.05$ full-GR spectrum contains several distinct peaks on the high-frequency side of the dominant resonance. The corresponding second-order spectrum has no comparable sequence. A useful reference for these features follows from the radiation sound speed, $c_s^2 = \mathrm{d}p/\mathrm{d}\rho = 1/3$. Scalar acoustic oscillations concentrated near $k_\star$ have characteristic frequency $c_s k_\star$, and their nonlinear products can generate higher sum-frequency channels. Matching such a channel to the tensor frequency suggests the approximate locations
\begin{equation}
    \frac{k_n}{k_\star} \simeq n c_s = \frac{n}{\sqrt{3}}.
    \label{eq:width-acoustic-resonances}
\end{equation}
The $n = 2$ guide corresponds to the dominant second-order resonance. A peak near the $n = 3$ guide was previously reported in calculations including third-order corrections~\cite{Yuan:2019udt,Zhou:2021vcw,Chang:2022nzu,Wang:2023sij,Zhao:2026jax}. The narrow-spectrum full-GR result shows maxima near the $n = 3$, $4$, and $5$ guides. Their alignment with Eq.~\eqref{eq:width-acoustic-resonances} supports the interpretation of the peak sequence in terms of higher acoustic resonances.

Increasing the width to $\sigma_\zeta = 0.1$ makes the additional features less sharply separated. For $\sigma_\zeta = 0.2$ and $0.3$, the high-frequency spectrum is smoother and individual higher resonances are no longer readily distinguishable. A broader primordial spectrum supplies a wider range of scalar acoustic frequencies, whose nonlinear combinations spread the sum-frequency contributions around the resonant locations. The loss of peak contrast is therefore consistent with the broadening and overlap of neighboring acoustic contributions.

At $A_\zeta = 10^{-2}$, the narrow-spectrum resonances also become less prominent, and the full-GR high-frequency spectra for the four widths lie closer together than their second-order counterparts. Increasing either the primordial width or amplitude thus produces a smoother high-frequency contribution, although visible width dependence remains.

\subsection{Suppression of the dominant peak and integrated spectral power}

To quantify changes in the dominant peak and accumulated spectral power separately, we define the cumulative spectral power
\begin{equation}
    \mathcal{E}(K) \equiv \int_{k_{\min}}^K \Omega_{\mathrm{GW}}^{\mathrm{met}}(k)\,\mathrm{d}\ln k,
    \label{eq:gw-cumulative-spectrum}
\end{equation}
where $K$ is the upper wave-number cutoff and $k_{\min} = 2\pi/L = 0.05k_\star$ is the first nonzero numerical bin. We define $\mathcal{E}_{(2)}(K)$ analogously using the numerical second-order spectrum at the same primordial amplitude and width. Using Eq.~\eqref{eq:gw-cumulative-spectrum}, we introduce the ratios
\begin{equation}
    \begin{aligned}
        R_{\mathrm{p}} &\equiv \frac{\displaystyle\max_k\Omega_{\mathrm{GW}}^{\mathrm{met}}(k)}{\displaystyle\max_k\Omega_{\mathrm{GW}}^{(2)}(k)}, \\
        R_{\mathcal{E}}(K) &\equiv \frac{\mathcal{E}(K)}{\mathcal{E}_{(2)}(K)}.
    \end{aligned}
    \label{eq:gw-diagnostic-ratios}
\end{equation}
Each maximum is taken separately over the resolved spectral bins with $k/k_\star < 3$. We evaluate the integrated-power ratio at $K = 3k_\star$. The amplitude and width dependence of both ratios is implicit.

\begin{figure*}[htbp]
    \centering
    \includegraphics[width=0.95\linewidth]{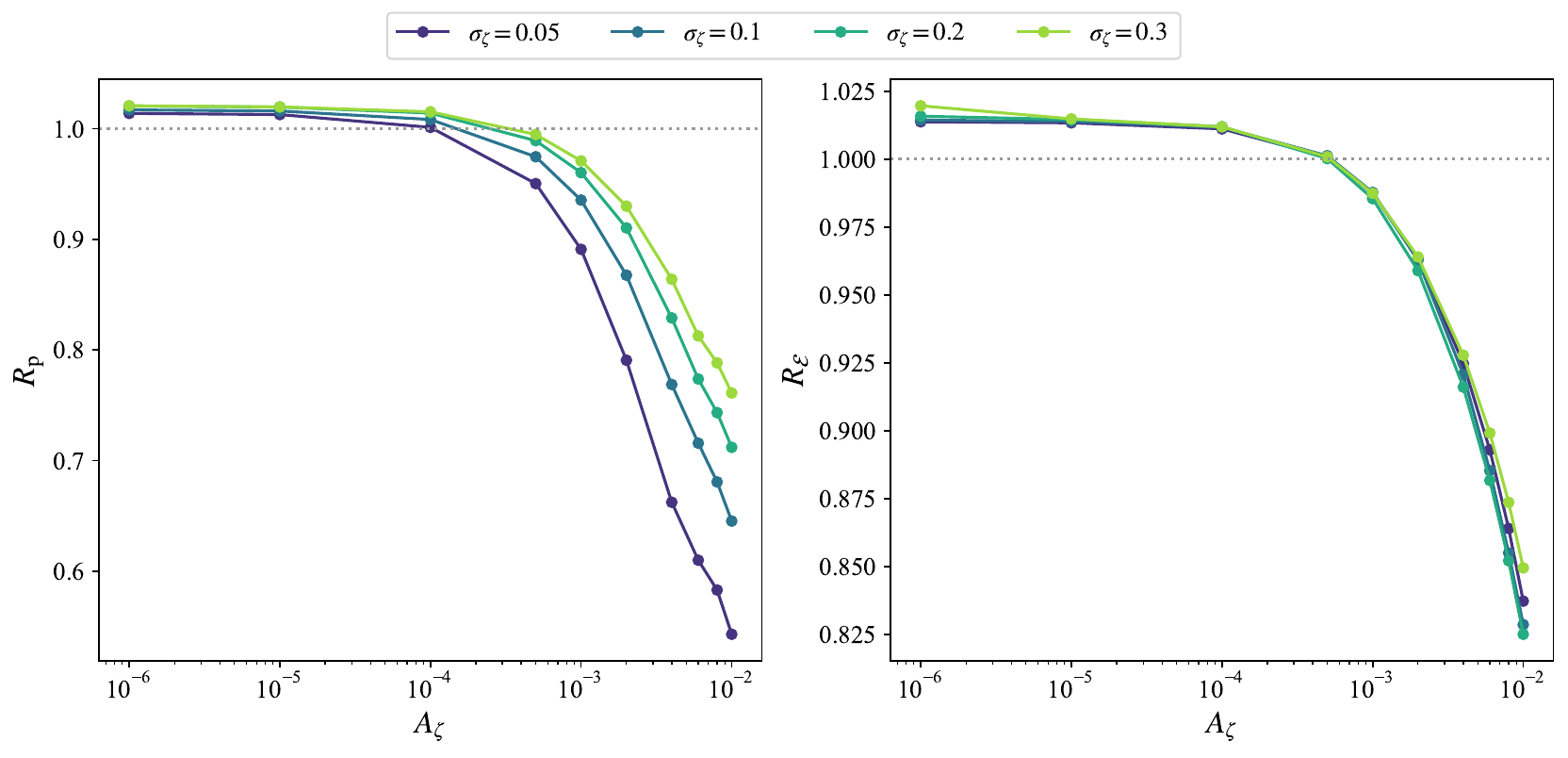}
    \caption{Primordial-width dependence of spectral suppression relative to the numerical second-order result. The left panel shows the peak-height ratio $R_{\mathrm{p}}$, using $k/k_\star < 3$. The right panel shows the integrated-power ratio $R_{\mathcal{E}}$, using $0.05 \leq k/k_\star \leq 3$. Colors distinguish the four lognormal widths, with the same numerical setup and output time as in Fig.~\ref{fig:primordial-width-spectra}. Points denote the ten simulated amplitudes at each width. Dotted horizontal lines indicate unity.}
    \label{fig:primordial-width-suppression}
\end{figure*}

The left panel of Fig.~\ref{fig:primordial-width-suppression} shows that the dominant peak is progressively suppressed as $A_\zeta$ increases at every width. The weak-amplitude ratios remain within a few percent of unity. At larger amplitudes, the suppression is more pronounced for narrower primordial spectra: for $A_\zeta = 10^{-2}$, the reduction relative to the width-matched second-order peak ranges from about $46\%$ at $\sigma_\zeta = 0.05$ to $24\%$ at $\sigma_\zeta = 0.3$.

By contrast, the integrated-power ratios in the right panel remain much closer across the four widths. At small amplitudes, they are all close to unity. At $A_\zeta = 10^{-2}$, the integrated power is reduced by roughly $15\%$--$18\%$ for all four widths. The integrated suppression is thus appreciably less sensitive to the primordial width than the peak-height suppression. Changing the upper integration limit from $3k_\star$ to $2.5k_\star$ or $4k_\star$ changes $R_{\mathcal{E}}$ only at the sub-percent level throughout the scan.

The distinction between the two ratios is physically informative. Broadening and overlap of resonances can substantially change a local maximum while having a smaller effect on the accumulated power. The high-frequency excess partly compensates for the reduction near the dominant resonance, but the integrated-power ratio remains below unity at larger amplitudes for every width. The spectral redistribution is therefore accompanied by a net deficit within the specified band.

The two figures thus establish a clear distinction: primordial width strongly affects the visibility of higher resonances and the fractional suppression of the dominant peak, while the integrated-power suppression changes much less.

\section{Conclusions and discussion}
\label{sec:conclusions}

In this work, we have investigated the extraction and gauge dependence of SIGWs in full numerical relativity, as well as the influence of the primordial spectral width. We evolved the coupled Einstein--radiation system from Gaussian primordial curvature perturbations with a lognormal power spectrum, without truncating the subsequent dynamics at a finite perturbative order.

We compared a metric-perturbation-based extraction prescription, using a background defined by the proper volume of each numerical slice, with direct TT projection of the conformal trace-free extrinsic curvature. In the baseline gauge, the two prescriptions recover the second-order spectrum in the weak-amplitude regime and agree closely on the suppressed dominant resonance and enhanced high-frequency contribution at larger amplitudes. The nonlinear spectral changes therefore persist under a change of the projected tensor, including a prescription whose projected tensor does not explicitly depend on a background scale factor.

We also compared the extracted spectra under different slicing and spatial-threading choices. Both diagnostics can exhibit substantial departures from the second-order reference when an active shift driver is used, while geodesic slicing produces large enhancements and a pronounced separation between the diagnostics even at weak amplitude. By contrast, the zero-shift cosmic-time and conformal-time prescriptions give nearly overlapping spectra at weak amplitude, and the principal spectral features remain stable under moderate changes of the lapse coefficient around the baseline choice. Together with recovery of the perturbative limit, these results support the conformal-time, zero-shift gauge adopted for the nonlinear comparisons.

The visibility of the higher acoustic structure depends strongly on the primordial width. For narrow spectra, the full-GR evolution generates additional maxima near $k/k_\star \simeq n/\sqrt{3}$, beyond the dominant second-order resonance. Broadening the primordial spectrum reduces their contrast and produces a smoother high-frequency contribution, consistent with the broadening and overlap of acoustic resonances. At sufficiently large primordial amplitudes, the additional peaks also become less distinct. A multipeaked SIGW spectrum can thus arise from nonlinear evolution of a Gaussian curvature field with a single peak in its primordial power spectrum.

The dominant-peak suppression and the integrated-power suppression have different dependences on the primordial width. At $A_\zeta = 10^{-2}$, the dominant peak is reduced relative to the second-order result by approximately $46\%$ for $\sigma_\zeta = 0.05$ and $24\%$ for $\sigma_\zeta = 0.3$, whereas the integrated power is reduced by about $15\%$--$18\%$ across all four widths. These results indicate that the local peak height is more sensitive to spectral width than the accumulated power. Although nonlinear evolution generates additional high-frequency power, this contribution does not fully compensate for the deficit around the dominant resonance. The full-GR spectrum therefore cannot be reproduced by adding an everywhere nonnegative higher-order contribution to the second-order prediction.

Our quantitative comparisons support the use of the metric-perturbation-based extraction and the conformal-time, zero-shift gauge for the fully nonlinear spectral analysis. Numerical instabilities currently limit our exploration of larger primordial amplitudes. Extending the stable amplitude range and identifying the nonlinear couplings responsible for the additional resonances and peak suppression are important next steps. Extending the analysis to other primordial spectral shapes and non-Gaussian initial conditions would further clarify how nonlinear evolution modifies the inference of primordial fluctuations from a measured SIGW spectrum.

Overall, our results establish a numerical framework for investigating fully nonlinear SIGWs, clarify the role of GW diagnostics and gauge choices, and reveal that the visibility of higher acoustic resonances and dominant-peak suppression are substantially more sensitive to the primordial spectral width than the suppression of integrated spectral power.

\begin{acknowledgments}
    This work is supported by the National Key Research and Development Program of China Grants (No. 2021YFC2203004 and No. 2021YFA0718304) and the National Natural Science Foundation of China Grants (No. 12422502, No. 12547110, No. 12588101, No. 12235019, and No. 12447101). X.-X. Z. acknowledges support from the Special Fund for Theoretical Physics of the National Natural Science Foundation of China (NSFC) under Grant No.12647134.
\end{acknowledgments}

\appendix

\section{Fluid evolution scheme}\label{app:fluid}

In this Appendix, we describe the analytic conserved-to-primitive conversion and the numerical discretization of Eq.~\eqref{eq:fluidconservation}.

\subsection{Conserved-to-primitive recovery}

Before each evaluation of the evolution equations, we recover the Eulerian variables from their densitized counterparts,
\begin{equation}
    E = \frac{\mathcal{E}}{\sqrt{\gamma}}, \qquad S_i = \frac{\mathcal{S}_i}{\sqrt{\gamma}}.
\end{equation}
Defining the squared momentum magnitude $S^2 \equiv \gamma^{ij}S_iS_j$, the fluid projections imply $S^2 = (E + p)^2v^2$. For the linear barotropic equation of state, eliminating the Lorentz factor gives
\begin{equation}
    \omega\rho^2 + (1 - \omega)E\rho - (E^2 - S^2) = 0.
\end{equation}
For $\omega > 0$, the physical root and the velocity are
\begin{equation}
    \begin{aligned}
        \rho &= \frac{\sqrt{(1 - \omega)^2E^2 + 4\omega(E^2 - S^2)} - (1 - \omega)E}{2\omega}, \\
        v^i &= \frac{\gamma^{ij}S_j}{E + p}.
    \end{aligned}
\end{equation}
The remaining primitive quantities follow from $p = \omega\rho$ and $W = (1 - v^2)^{-1/2}$. Thus, the conversion requires no iterative root finder.

\subsection{WENO-Z5 reconstruction and numerical flux}

For the fluid fluxes, we reconstruct the primitive variables $(\rho,v^i)$ component by component using the five-point weighted essentially nonoscillatory reconstruction of the WENO-Z type (WENO-Z5)~\cite{2008JCoPh.227.3191B}. For each left-biased stencil, its three candidate polynomials have ideal weights $d_r = (1/10,6/10,3/10)$, and the nonlinear weights are
\begin{equation}
    \begin{aligned}
        \widehat{w}_r &= d_r\left[1 + \left(\frac{\tau_5}{\beta_r + \epsilon_{\mathrm{W}}}\right)^{p_{\mathrm{W}}}\right], \\
        w_r &= \frac{\widehat{w}_r}{\sum_{s = 0}^{2}\widehat{w}_s}, \qquad \tau_5 = |\beta_0 - \beta_2|.
    \end{aligned}
\end{equation}
Here, $\beta_r$ are the usual Jiang--Shu smoothness indicators, and the right-biased state follows by reflecting the stencil. We use $p_{\mathrm{W}} = 2$ and a fixed $\epsilon_{\mathrm{W}} = 10^{-12}$ for all primitive components. The lapse, shift, and conformal metric variables are interpolated to the interface with the fourth-order midpoint stencil. The reconstructed primitives and common interface geometry determine the left and right conserved states and physical fluxes.

We combine the states with the Harten--Lax--van Leer--Einfeldt (HLLE) numerical flux~\cite{1988SJNA...25..294E},
\begin{equation}
    \widehat{\boldsymbol{\mathcal{F}}} = \frac{s_+\boldsymbol{\mathcal{F}}_L - s_-\boldsymbol{\mathcal{F}}_R + s_+s_-(\boldsymbol{\mathcal{U}}_R - \boldsymbol{\mathcal{U}}_L)}{s_+ - s_-},
\end{equation}
where $s_- \leq 0$ and $s_+ \geq 0$ bound the characteristic speeds of both interface states, including the relativistic acoustic speeds with $c_s = \sqrt{\omega}$. The conservative update uses the difference of adjacent numerical fluxes divided by $\Delta x$, together with the local geometric source. Primitive recovery is repeated at each Runge--Kutta stage.

\section{Resolution and constraint tests}

\begin{figure*}[htbp]
    \centering
    \includegraphics[width=0.95\linewidth]{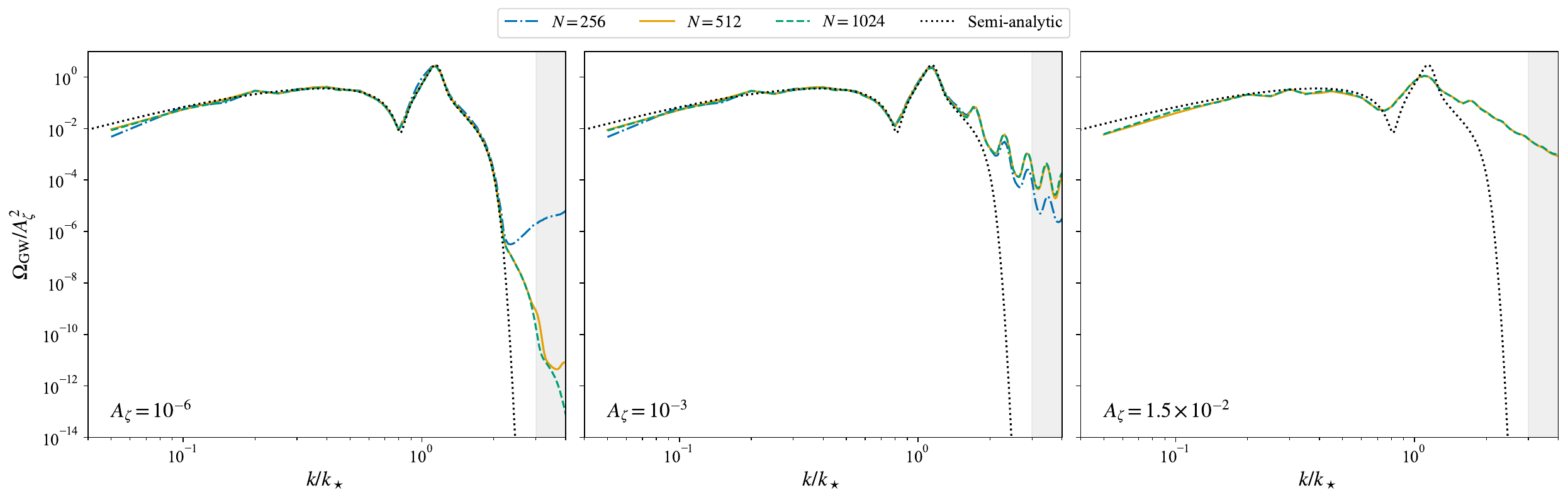}
    \caption{Resolution dependence of the metric-perturbation-based full-GR spectra, with other settings fixed to the baseline. From left to right, the panels show $A_\zeta = 10^{-6}$, $10^{-3}$, and $1.5\times10^{-2}$. Blue dash-dotted, orange solid, and green dashed curves correspond to $N = 256$, $512$, and $1024$, respectively. The strongest case has only the two finer resolutions. All spectra are divided by $A_\zeta^2$. The black dotted curve is the semianalytic prediction.}
    \label{fig:resolution-spectra}
\end{figure*}

We assess the resolution dependence of the principal spectra using $N = 256$, $512$, and $1024$, with all other settings fixed to the baseline. Fig.~\ref{fig:resolution-spectra} shows the metric-perturbation-based spectra for $A_\zeta = 10^{-6}$, $10^{-3}$, and $1.5\times10^{-2}$, representing the weak-amplitude limit, the regime with distinct higher acoustic features, and the largest production amplitude. The first two cases have three resolutions, while the strongest case includes $N = 512$ and $1024$, since the coarsest evolution did not reach the final epoch.

At each resolution, the full-GR and second-order calculations use the same sampled field. We therefore also compare their peak-height and integrated-power ratios. At $A_\zeta = 10^{-6}$, all three resolutions recover the principal resonance and rapid high-frequency decline. The peak-height and integrated-power ratios approach unity as the resolution increases, reaching percent-level agreement with the corresponding numerical second-order reference on the two finer grids.

At $A_\zeta = 10^{-3}$, the higher acoustic structure persists with increasing resolution. The $N = 512$ and $1024$ spectra reproduce similar locations and contrast for the leading additional maxima, while the coarser grid differs more strongly in high-frequency amplitude. Between the two finer grids, the peak-height ratio changes by less than a percent and the integrated-power ratio by about a percent. These comparisons support the stability of the acoustic pattern and main-peak suppression.

For $A_\zeta = 1.5\times10^{-2}$, both finer-grid spectra exhibit a suppressed dominant resonance and enhanced high-frequency power. Increasing $N$ from $512$ to $1024$ raises the peak-height and integrated-power ratios by approximately $3$ and $4$ percentage points, respectively. Thus, the nonlinear effects persist with increasing resolution.

We also monitor the coordinate-volume root-mean-square residuals of the constraints in Eq.~\eqref{eq:constraints},
\begin{equation}
    \begin{aligned}
        \|\mathscr{H}\|_2 &= \left[\frac{1}{L^3}\int \mathscr{H}^2\,\mathrm{d}^3x\right]^{1/2}, \\
        \|\mathscr{M}\|_2 &= \left[\frac{1}{L^3}\int \delta^{ij}\mathscr{M}_i\mathscr{M}_j\,\mathrm{d}^3x\right]^{1/2}.
    \end{aligned}
\end{equation}

\begin{figure*}[htbp]
    \centering
    \includegraphics[width=0.95\linewidth]{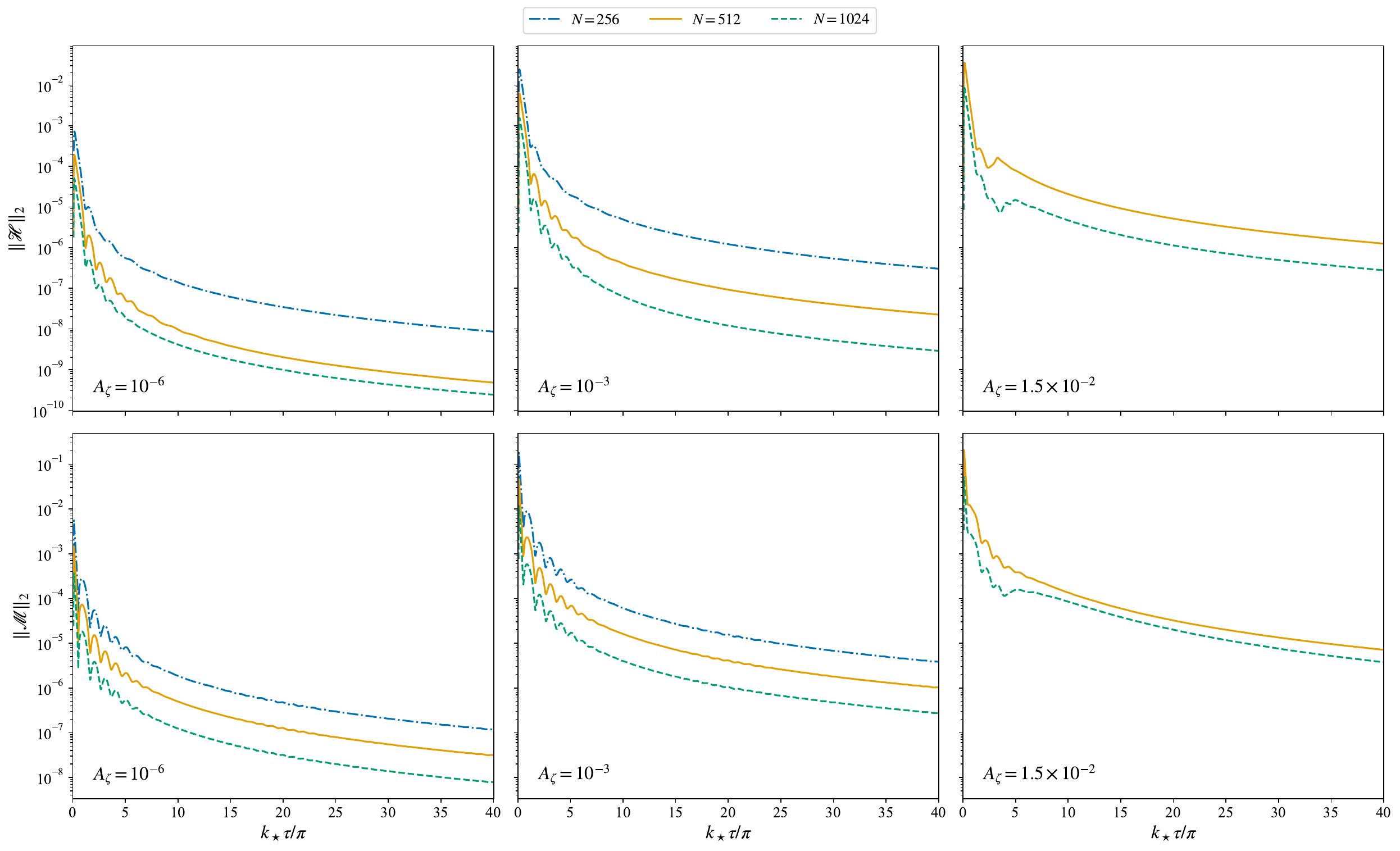}
    \caption{Evolution of the coordinate-volume root-mean-square constraint residuals for the simulations in Fig.~\ref{fig:resolution-spectra}. The top and bottom rows show $\|\mathscr{H}\|_2$ and $\|\mathscr{M}\|_2$, respectively. From left to right, the columns correspond to $A_\zeta = 10^{-6}$, $10^{-3}$, and $1.5\times10^{-2}$. The last column includes only the two finer resolutions. Blue dash-dotted, orange solid, and green dashed curves distinguish $N = 256$, $512$, and $1024$, respectively.}
    \label{fig:resolution-constraints}
\end{figure*}

Fig.~\ref{fig:resolution-constraints} shows a clear reduction of both Hamiltonian and momentum residuals with increasing resolution at all three amplitudes. These constraint histories provide a complementary check of the evolution alongside the spectral comparisons.

Together, the spectral and constraint comparisons support the weak-amplitude agreement, the higher acoustic structure, and the substantial suppression of both the dominant peak and integrated spectral power in the finer-grid calculations.

\bibliography{ref}

\end{document}